\documentclass[letterpaper,11pt]{article}

\usepackage[margin=1in]{geometry}
\usepackage{amsmath,amssymb,amsthm,amsfonts,mathtools}
\usepackage{braket}
\usepackage{bm}
\usepackage{bbold}
\usepackage{enumitem}
\usepackage[normalem]{ulem}
\usepackage{xcolor}
\usepackage{authblk}
\usepackage[page,titletoc]{appendix}
\usepackage{algorithm}
\usepackage{algorithmic}
\usepackage{booktabs}
\usepackage{tikz}
\usepackage{tikz-cd}
\usepackage{quantikz}
\usetikzlibrary{arrows.meta, bending}
\definecolor{navy}{RGB}{23,63,108}

\definecolor{edcolor}{RGB}{200,80,0}

\usepackage{scalerel}
\usepackage{float}
\usepackage{graphicx}
\usepackage{verbatim}
\usepackage{cite}
\usepackage{mdframed}

\usepackage[colorlinks=true, allcolors=blue, linktocpage=true]{hyperref}

\newtheorem{theorem}{Theorem}[section]
\newtheorem{lemma}[theorem]{Lemma}

\DeclareMathOperator{\poly}{poly}
\DeclareMathOperator{\polylog}{polylog}
\newcommand{\Grow}{\mathsf{Grow}}
\newcommand{\Move}{\mathsf{Move}}
\newcommand{\Mix}{\mathsf{Mix}}

\makeatletter

\skip\@mpfootins = \skip\footins
\newcommand{\symshape}{\begin{tikzpicture}[x=.26cm,y=.26cm,baseline=-.07cm]\draw (0,0) rectangle (3,1);\draw(1,0)--(1,1) (2,0)--(2,1);\end{tikzpicture}}
\newcommand{\mixedshape}{\begin{tikzpicture}[x=.26cm,y=.26cm,baseline=.06cm]\draw(0,0)--(1,0)--(1,1)--(2,1)--(2,2)--(0,2)--cycle;\draw(0,1)--(1,1) (1,1)--(1,2);\end{tikzpicture}}
\newcommand{\altshape}{\begin{tikzpicture}[x=.26cm,y=.26cm,baseline=.17cm]\draw(0,0) rectangle(1,3);\draw(0,1)--(1,1) (0,2)--(1,2);\end{tikzpicture}}
\newcommand{\firsttableau}{\begin{tikzpicture}[x=.39cm,y=.39cm,baseline=.10cm]\draw(0,0)--(1,0)--(1,1)--(2,1)--(2,2)--(0,2)--cycle;\draw(0,1)--(1,1) (1,1)--(1,2);\node at(.5,1.5){\small1};\node at(1.5,1.5){\small2};\node at(.5,.5){\small3};\end{tikzpicture}}
\newcommand{\secondtableau}{\begin{tikzpicture}[x=.39cm,y=.39cm,baseline=.10cm]\draw(0,0)--(1,0)--(1,1)--(2,1)--(2,2)--(0,2)--cycle;\draw(0,1)--(1,1) (1,1)--(1,2);\node at(.5,1.5){\small1};\node at(1.5,1.5){\small3};\node at(.5,.5){\small2};\end{tikzpicture}}

\newcommand{\tabone}{\begin{tikzpicture}[x=.39cm,y=.39cm,baseline=-.095cm]\draw(0,0) rectangle(1,1);\node at(.5,.5){\small1};\end{tikzpicture}}
\newcommand{\tabrowtwo}{\begin{tikzpicture}[x=.39cm,y=.39cm,baseline=-.095cm]\draw(0,0) rectangle(2,1);\draw(1,0)--(1,1);\node at(.5,.5){\small1};\node at(1.5,.5){\small2};\end{tikzpicture}}
\newcommand{\tabcoltwo}{\begin{tikzpicture}[x=.39cm,y=.39cm,baseline=.10cm]\draw(0,0) rectangle(1,2);\draw(0,1)--(1,1);\node at(.5,1.5){\small1};\node at(.5,.5){\small2};\end{tikzpicture}}
\newcommand{\tabrowthree}{\begin{tikzpicture}[x=.39cm,y=.39cm,baseline=-.095cm]\draw(0,0) rectangle(3,1);\draw(1,0)--(1,1) (2,0)--(2,1);\node at(.5,.5){\small1};\node at(1.5,.5){\small2};\node at(2.5,.5){\small3};\end{tikzpicture}}
\newcommand{\tabcolthree}{\begin{tikzpicture}[x=.39cm,y=.39cm,baseline=.295cm]\draw(0,0) rectangle(1,3);\draw(0,1)--(1,1) (0,2)--(1,2);\node at(.5,2.5){\small1};\node at(.5,1.5){\small2};\node at(.5,.5){\small3};\end{tikzpicture}}

\renewcommand\subsubsection{\@startsection{subsubsection}{3}{\z@}%
                                   {-2.3ex\@plus -1ex \@minus -.5ex}%
                                   {1ex \@plus .2ex \@minus .2ex}%
                                   {\normalfont\normalsize\bfseries}}
\renewcommand\paragraph{\@startsection{paragraph}{4}{\z@}%
                                   {1.75ex \@plus1ex \@minus.2ex}%
                                   {-1em}%
                                   {\normalfont\normalsize\bfseries}}
\renewcommand\subparagraph{\@startsection{subparagraph}{5}{\z@}%
                                   {1.75ex \@plus1ex \@minus .2ex}%
                                   {-1em}%
                                   {\normalfont\normalsize\itshape}}

\renewcommand{\@dotsep}{10000}

\def\fnum@figure{\textbf{\figurename\nobreakspace\thefigure}}
\def\fnum@table{\textbf{\tablename\nobreakspace\thetable}}

\allowdisplaybreaks
\numberwithin{equation}{section}

\makeatletter
\newcommand{\subalign}[1]{%
  \vcenter{%
    \Let@ \restore@math@cr \default@tag
    \baselineskip\fontdimen10 \scriptfont\tw@
    \advance\baselineskip\fontdimen12 \scriptfont\tw@
    \lineskip\thr@@\fontdimen8 \scriptfont\thr@@
    \lineskiplimit\lineskip
    \ialign{\hfil$\m@th\scriptstyle##$&$\m@th\scriptstyle{}##$\hfil\crcr
      #1\crcr
    }%
  }%
}
\makeatother

\begin{document}

\title{An efficient quantum Fourier transform over the symmetric group}

\author[1]{Joel Rajakumar}
\author[2]{Dikshant Rathore}
\author[1]{Leo Zhou}

\affil[1]{\small{\it{Electrical \& Computer Engineering Department, University of California, Los Angeles, CA 90095, USA}}}
\affil[2]{\small \it Mani L. Bhaumik Institute for Theoretical Physics, Department of Physics and Astronomy, \authorcr 
\small \it  University of California, Los Angeles, CA 90095, USA}

\date{December 10, 2026}

\maketitle

\begin{abstract}
We construct an explicit circuit implementation of the quantum Fourier transform (QFT) over the symmetric group $S_n$ using $\widetilde{O}(n^{5/2})$ one- and two-qubit gates and $\widetilde{O}(n)$ qubits.
This improves upon the prior state of the art using $\widetilde{O}(n^{3})$ gates by Bruinsma, Grinko, and Ozols~\cite{bgo} via Beal's construction~\cite{beals}.
Our reduction in gate complexity is achieved via replacing the $O(n)$-step inner loop in the Beals-type construction that uncomputes an ancilla register by an $O(n^{1/2})$-step oblivious amplitude amplification protocol. To facilitate future implementation and improvement, we compute logical resource estimates for the QFT over $S_n$ at arbitrary $n$ in an open-source repository, and we identify the dominant constant factor costs.
\end{abstract}


\tableofcontents

\section{Introduction}
\label{sec:intro}

Quantum Fourier transforms (QFT) over finite groups are basic primitives in quantum
algorithms. For an abelian group, the transform diagonalizes the action of the group on itself and is used to solve the hidden subgroup problems such as factoring and discrete logarithm~\cite{shor1994algorithms, kitaev1995quantum}.
For a non-abelian group $G$, the transform maps the regular representation to a
direct sum of irreducible representations, and its output records the matrix entries of the irreps rather than single phases.
Although efficient circuits for the QFT are known for all abelian groups, no comparable constructions is known for all non-abelian groups except for a few limited families~\cite{MooreRockmoreRussell2006,QFTToolbox}. Here we focus on the symmetric group $S_n$ of permutations of $n$ objects. Its irreps are labeled by Young diagrams with $n$ boxes, and the quantum Fourier transform $F_n$ over $S_n$ maps a permutation to the matrix entries of its representation matrices in all irreps. In 1997, Beals \cite{beals} proposed the first efficient construction of $F_n$ by induction along the subgroup chain $S_1 \subset S_2 \subset \ldots \subset S_n$.

The search for a polynomial-time quantum algorithm for graph isomorphism
was an early motivation for Beals's quantum Fourier transform over the
symmetric group~\cite{beals,AHARONOV_1999}. Graph isomorphism reduces
to a hidden subgroup problem over the symmetric group, much as factoring
reduces to an abelian period-finding problem. In the graph isomorphism
setting, strong Fourier sampling on individual coset states is
insufficient~\cite{MooreRussellSchulman2005}. Joint measurements
on many coset states are known to be information-theoretically sufficient, but whether they can be implemented efficiently enough to yield a
polynomial-time algorithm remains open~\cite{Ettinger_1999}. Besides this conjectured application of $F_n$, the transform also has established applications in quantum
representation theory. Krovi's construction of the high-dimensional
quantum Schur transform uses $F_n$ as a subroutine~\cite{Krovi_2019}. The Schur transform has recently been applied in sample-optimal mixed-state tomography ~\cite{pelecanos_2026}, and the high-dimensional Schur transform that uses $F_n$ can be favorable in certain parameter regimes \cite{burchardt2025highdimensionalquantumschurtransforms}. Furthermore, Bravyi
\emph{et al.}~\cite{BravyiGossetHavlicekSchatzki2025} prepare states whose
amplitudes are the characters of $S_n$ by applying $F_n$ to a superposition
over a conjugacy class. Larocca and
Havl\'i\v{c}ek~\cite{LaroccaHavlicek2025} further compute Kostka,
Littlewood-Richardson, plethysm, and Kronecker coefficients with algorithms
based on $F_n$.

Recently, Bruinsma, Grinko, and Ozols
(BGO)~\cite{bgo} worked out the cost of implementing Beals' circuit in detail, and with a suitable
choice of coset representatives, they obtain an upper bound of
$\widetilde O(n^3)$ one- and two-qubit gates, $\widetilde O(n^3)$ depth, and
$\widetilde O(n^{3/2})$ qubits, which is the best known gate count prior to the present work. Relatedly, a recent work by Rathore and Zhou~\cite{RathoreZhou2026} gave a Hamiltonian-based algorithm
for the quantum character transform over $S_n$, which uses
$\widetilde O(n^{5/2})$ gates and $O(n)$ qubits. The quantum character
transform is the restriction of $F_n$ to class functions, with the
representation-matrix indices traced out. Whether ideas in \cite{RathoreZhou2026} can be
harnessed to realize the full quantum Fourier transform at a cost below
$\widetilde O(n^3)$ was left as an open question.

In this work, we answer this question by constructing a circuit for the quantum Fourier transform over $S_n$
using $\widetilde O(n^{5/2})$ gates and $O(n\log n)$ qubits (Theorem~\ref{cor:intro-qft}). We keep the inductive structure of
Beals, in which each step $m=2,\ldots,n$ must erase a register that
stores where the permutation sends $m$. Both Beals and BGO erase this register one value at
a time, in $m$ sequential stages of $\widetilde O(m)$ gates. Instead, we erase all values together by exact
oblivious amplitude amplification~\cite{Berry2014,Brassard2002}, with
$O(\sqrt m)$ applications of a circuit consisting of $\widetilde O(m)$ gates.

\subsection{Background and prior work}
\label{sec:intro-prior}

Moore,
Rockmore, and Russell~\cite{MooreRockmoreRussell2006} placed Beals' construction in a general
framework for groups with a chain of subgroups and adapted bases, and their
analysis gives $\widetilde O(n^4)$ gates for $S_n$~\cite{bgo}. Kawano and
Sekigawa~\cite{KawanoSekigawa2013,KawanoSekigawa2016} introduced a second
induction relation and claimed $\widetilde O(n^3)$ gates are sufficient. BGO~\cite{bgo} showed that a
corrected version of the Kawano-Sekigawa circuit uses $\widetilde O(n^{7/2})$ gates, and as mentioned, provided the existing state-of-the-art $\widetilde{O}(n^3)$-gate from an optimized Beals construction. We remark that while BGO claimed an $\tilde{O}(n^{3/2})$ upper bound~\cite[Theorem 1.1]{bgo} on the number of qubits needed in their construction, it appears that $\tilde{O}(n)$ qubits suffices \cite[Lemma 4.5]{bgo}. Our construction explicitly bounds the constant factors of the space overhead at leading order and we require $\frac32 n \log n + O(n)$ qubits for fixed error. Table~\ref{tab:intro-comparison}
summarizes the gate counts of known constructions.

\begin{table}[h]
\centering
\begin{tabular}{lcc}
\toprule
Construction & Gates \\
\midrule
Beals, as analyzed in Refs.~\cite{MooreRockmoreRussell2006,bgo} & $\widetilde O(n^4)$ \\
Kawano-Sekigawa, corrected by BGO~\cite{KawanoSekigawa2016,bgo} & $\widetilde O(n^{7/2})$ \\
Bruinsma-Grinko-Ozols~\cite{bgo} & $\widetilde O(n^3)$\\
This work & $\widetilde O(n^{5/2})$ \\
\bottomrule
\end{tabular}
\caption{Gate counts of circuits for the quantum Fourier transform over $S_n$.}
\label{tab:intro-comparison}
\end{table}

To achieve our improved construction, we apply amplitude amplification~\cite{Brassard2002}, which raises the amplitude of a marked
component (such as the state where the `garbage' is uncomputed) by alternating two reflections about the input state and the marked state. An amplitude of exactly one can be reached on the marked state when the input state and the reflection about it are chosen suitably.
Berry \emph{et al.}~\cite{Berry2014} further showed that the reflection about the
input state can be replaced by a reflection about a subspace corresponding to many valid input states. This
oblivious and exact form acts coherently on superpositions of inputs, which is required in the induction
step of Beals.

A key inspiration for this work is the quantum character transform of Rathore and Zhou~\cite{RathoreZhou2026}, where the same uncomputation problem arises, and amplitude amplification is applied to gives an $O(n^{1/2})$ speedup in the erasure step.

\subsection{Overview of our circuit construction}

We now give an overview of how our circuit for the quantum Fourier transform $F_n$ over the symmetric group $S_n$ is constructed.
For this section, we will treat as a black box many of the definitions and subroutines that we take from prior work.
The formal definition of $F_n$ and the detailed explanation of the subroutines will be deferred  to the later sections. 

\paragraph{An inductive construction.} We begin by explaining at a high level why the Fourier transform $F_n$ can be constructed inductively along the subgroup chain $S_1 \subset S_2 \subset \cdots \subset S_n$, as shown in \cite{beals}.

For $m=2,3,\ldots,n$, consider the symmetric group $S_m$, which is the group of $m!$ permutations of
$\{1,\ldots,m\}$.
To set notation, we compose permutations from right
to left, i.e., $(gh)(x)=g(h(x))$. Observe that the adjacent transpositions
\begin{equation}
  \sigma_i=(i,i+1)\,,\qquad 1\le i\le m-1\,,
  \label{eq:sigma}
\end{equation}
generate $S_m$, so every permutation is a product of them.

The first step is to notice that any $g \in S_m$ can be written as a composition of a `cycle' and an element $h \in S_{m-1}$, and this is what enables the induction. We will denote cycles as
\begin{equation}\label{eq:cycle}
(j,\ldots,m)= \sigma_j\sigma_{j+1}\cdots\sigma_{m-1},
\qquad 1\le j\le m.
\end{equation}
The case $j=m$ is the identity. Every $g\in S_m$ has a unique factorization
\begin{equation}\label{eq:factor}
g=(j,\ldots,m)h,
\qquad
\text{where}
\qquad j=g(m),
\qquad h=(j,\ldots,m)^{-1}g\in S_{m-1}.
\end{equation}
Thus, the `left cosets'
$(j,\ldots,m)S_{m-1}$ partition $S_m$ according to the image
of $m$. We call $j$ the \emph{coset digit}, and set aside a register of qubits to
store this integer in binary at every $m$. Repeating the factorization gives
\begin{equation}\label{eq:digits}
g=(j_m,\ldots,m)\cdots(j_2,\ldots,2).
\end{equation}
Each coset digit refers to the permutation remaining after the
higher-level factors have been removed.
Note, regardless of how the permutation $g$ is provided as an input, it can always be preprocessed into the input encoding $\ket{j_m} \otimes \ket{j_{m-1}}\otimes \cdots \otimes\ket{j_2}$ efficiently (with $\widetilde{O}(n^2)$ gates, which is less than the total complexity).

The key insight by Beals \cite{beals} is that one can construct $F_m$ inductively, given the ability to implement the following transformation coherently:
\begin{equation} \label{eq:target}
\ket {j_m}\otimes F_{m-1}\ket{h_m}
\longmapsto F_m\ket{(j_m,\ldots,m)h_m},
\end{equation}
where $\ket{h_m} = \ket{j_{m-1}}\otimes \cdots \otimes\ket{j_2}$.

\paragraph{The circuit schematics.}
To execute the transformation \eqref{eq:target}, we use two circuit primitives $\Grow$ and $\Move$ from BGO~\cite{bgo}, each costing about $\tilde{O}(m)$ gates. We defer the details of these subroutines to Section~\ref{sec:circuit-primitives}. The relevant fact is that applying $\Grow$ and then $\Move$ gives the correct
output on each valid input, although the digit $j_m$ is still stored and is correlated with the output. That is, 
\begin{equation} 
\Move \cdot \Grow \ket {j_m}\otimes F_{m-1}\ket{h_m}
\longmapsto \ket{j_m} \otimes F_m\ket{(j_m,\ldots,m)h_m}.
\end{equation}
This sequence of operations alone is not sufficient for the inductive step for $F_m$ because applying such a transformation on a superposition of multiple values of $j_m$ could produce an output with undesired entanglement between the digit register and the QFT output register.
The main remaining hurdle is to \emph{erase} $j_m$, that is, to reset the $m$-th digit register
to $\ket0$ coherently, for every component of a superposition simultaneously.

The best prior construction due to BGO~\cite{bgo} erases
the digit one possible value at a time. That is, $j_m$ can take values between $j' = 1,\ldots,m$, and for each one we perform $\Grow$ and $\Move$, and ensure that $j_m$ has been erased for all $j_m \leq j'$. 
\begin{algorithm}[H]
\caption{Fourier transform over $S_n$, following Beals/BGO (schematic)}
\label{alg:bgo}
\begin{algorithmic}[1]
\REQUIRE $\ket{j_n,\ldots,j_2}$ encoding $g$
\ENSURE $F_n\ket g$
\FOR{each level $m=2,\ldots,n$}
  \FOR{each digit value $j'=1,\ldots,m$}
    \STATE Apply controlled versions of $\Grow$ and $\Move$ to swap only the computational basis states $\ket {j'}\otimes F_{m-1}\ket {h_m}
\longleftrightarrow 
  \ket{0}\otimes F_m\ket{(j',\ldots,m)h_m}$, using $\tilde{O}(m)$ gates.
  \ENDFOR
\ENDFOR
\end{algorithmic}
\end{algorithm}
Each step $m =2,\dots,n$ therefore runs $m$ stages of
$\widetilde O(m)$-gate subroutines. Thus, there are
$\widetilde O(n^3)$ gates in total.

In contrast, our construction replaces the inner loop over possible digit values $j'$ with amplitude amplification. The key observation is that we can apply a simple rotation gate on the digit register so that every digit value $j'$ is
reset to $0$ with some non-zero amplitude, close to $1/\sqrt m$, regardless of the
input state. We call this a \textit{partial erasure}. Because this success amplitude does not depend on the input,
oblivious amplitude amplification~\cite{Berry2014} can raise it to exactly
one on arbitrary superpositions of inputs, thus resetting the digit register coherently. 
\begin{algorithm}[H]
\caption{Fourier transform over $S_n$, this work (schematic)}
\label{alg:ours}
\begin{algorithmic}[1]
\REQUIRE $\ket{j_n,\ldots,j_2}$ encoding $g$
\ENSURE $F_n\ket g$
\FOR{each level $m=2,\ldots,n$}
  \STATE \textbf{Attempt:} apply $\Move \cdot \Grow$ on the input, then partially
         erase $j_m$.
  \FOR{$k_m \approx \frac{\pi}{4}\sqrt m$ rounds of amplitude amplification}
    \STATE Reflect about $\ket{0}$ on the to-be-erased $j_m$ register 
    \STATE Reflect about ``output of the \textbf{Attempt}'' using $\widetilde{O}(m)$ gates
  \ENDFOR
\ENDFOR
\end{algorithmic}
\end{algorithm}
\noindent
The second reflection is carried
out by undoing the attempt, reflecting about valid inputs, and redoing the
attempt, so each round costs about $m$ gates. Each level therefore costs
about $m^{3/2}$ gates, which gives our main result:
\begin{theorem}[Quantum Fourier transform over $S_n$]
\label{cor:intro-qft}
For every $n\ge2$ and $\epsilon>0$, there is a circuit that implements $F_n$
to within $\epsilon$ in operator norm using
$O\bigl(n^{5/2}\,\polylog(n/\epsilon)\bigr)$ one- and two-qubit gates
and $\frac{3}{2}n \log_2 n + O(n) + \polylog (n/\epsilon)$ qubits.
\end{theorem}
As identified through our resource estimates, the arithmetic circuits to compute rotation angles (a coherent computation of $\arcsin$) are the dominant source of constant factor overheads and precision loss.
More precisely, the circuit applies at most $\frac\pi5n^{5/2}+n^2$ \textit{Young rotations}, which we define in Section \ref{sec:rotation-count}, each of which requires $\poly\log (n/\epsilon)$ gates to implement. For more precise and optimized estimates including constant factors, refer to our open-source repository \cite{RajakumarRathoreZhou2026Code}.

\subsection{Paper organization}
Section~\ref{sec:background} reviews the regular representation, the quantum
Fourier transform over $S_m$, and the basis of standard Young tableaux with
Young's orthogonal form. Section~\ref{sec:beals} reviews the induction map,
the tableau circuits of BGO, and Beals' sequential construction.
Section~\ref{sec:exact} constructs the forward pass and the mixing, proves the
forward and reverse actions of the attempt, and obtains the exact induction
step by amplitude amplification and counts its rotations, and completes the proof of Theorem~\ref{cor:intro-qft}.
We discuss possible extensions in Section~\ref{sec:discussion}.
Appendix~\ref{app:s3} works through the construction for $S_3$, and
Appendix~\ref{sec:resources} gives the resource estimates.

\section{Preliminaries}
\label{sec:background}

This section collects the background for the rest of the paper, and is
aimed at a reader with little existing background in representation theory.
We recall the regular representation of the symmetric group and its
decomposition into irreducible representations, and formally define the quantum
Fourier transform over $S_m$. We then describe the basis of standard Young
tableaux in which the transform is written, and the action of adjacent
transpositions on this basis, on which the circuits of the later sections are
built.

\subsection{Permutations and the regular representation}
\label{sec:regular}

A register that stores a permutation has one basis state $\ket g$ for each
$g\in S_m$, and these states span a space of dimension $m!$. Each
$h\in S_m$ acts on this space by left multiplication,
\begin{equation}
  L(h)\ket g=\ket{hg}\,.
  \label{eq:regular}
\end{equation}
In the basis $\{\ket g\}$, $L(h)$ is an $m!\times m!$ permutation matrix,
with a single $1$ in each row and each column and $0$ elsewhere. A
\emph{representation} of $S_m$ assigns to each $g\in S_m$ a matrix $R(g)$
such that
\begin{equation}
  R(gh)=R(g)\,R(h)\,.
  \label{eq:rep}
\end{equation}
Since $L(h)L(h')=L(hh')$, left multiplication is a representation, called
the \emph{regular representation}.

There exists an orthonormal basis in which every $L(h)$ is block diagonal,
with blocks that cannot be split further by a common change of basis. The
matrices on each block form an \emph{irreducible representation}, or
\emph{irrep}, of $S_m$. Since the $\sigma_i$ generate $S_m$, it suffices to
give the blocks of $L(\sigma_1),\ldots,L(\sigma_{m-1})$. For $S_3$, in such
a basis,
\begin{equation}
  L(\sigma_1) =
  \begin{pmatrix}
    \boxed{\, 1\,}&&&\\
    &\boxed{\begin{matrix}1&0\\0&-1\end{matrix}}&&\\
    &&\boxed{\begin{matrix}1&0\\0&-1\end{matrix}}&\\
    &&&\boxed{-1}
  \end{pmatrix},\qquad
  L(\sigma_2) =
  \begin{pmatrix}
    \boxed{\,1\,}&&&\\
    &\boxed{\begin{matrix}-\tfrac12&\tfrac{\sqrt3}2\\[2pt] \tfrac{\sqrt3}2&\tfrac12\end{matrix}}&&\\
    &&\boxed{\begin{matrix}-\tfrac12&\tfrac{\sqrt3}2\\[2pt] \tfrac{\sqrt3}2&\tfrac12\end{matrix}}&\\
    &&&\boxed{-1}
  \end{pmatrix}.
  \label{eq:s3blocks}
\end{equation}
In this basis, the regular representation of $S_3$ splits into four blocks,
of sizes $1$, $2$, $2$, and $1$. The first block is the trivial
representation, on which every permutation acts as $1$, and the last is the
sign representation, on which it acts as its sign $\pm1$.

\subsection{The quantum Fourier transform}
\label{sec:qft}

Two irreps are \emph{equivalent} if they are related by a change of basis.
We always choose the basis so that equivalent blocks carry the same
matrices, as the two $2\times2$ blocks in Eq.~\eqref{eq:s3blocks} do. We
label the inequivalent irreps of $S_m$ by $\lambda$, and write
$R_\lambda(g)$ for the matrix of $g$ in the irrep $\lambda$ and $d_\lambda$
for its dimension. Each irrep $\lambda$ occurs exactly $d_\lambda$ times in
the regular representation~\cite{sagan}, so counting dimensions gives
\begin{equation}
  \sum_{\lambda}d_\lambda^2=m!\,.
  \label{eq:dimension}
\end{equation}
For $S_3$, the irreps have dimensions $1$, $2$, and $1$, the
two-dimensional irrep occurs twice in Eq.~\eqref{eq:s3blocks}, and
$1^2+2^2+1^2=6$.

A vector of the block-diagonal basis is therefore labeled by an irrep
$\lambda$, a copy $Q\in\{1,\ldots,d_\lambda\}$ of $\lambda$, and a position
$P\in\{1,\ldots,d_\lambda\}$ within that copy, and we write it as
$\ket{\lambda,P,Q}$. The \emph{quantum Fourier transform} over $S_m$ is
\begin{equation}
  F_m\ket g
  =\sum_{\lambda}\sqrt{\frac{d_\lambda}{m!}}
  \sum_{P,Q=1}^{d_\lambda}\bra P R_\lambda(g)\ket Q\,\ket{\lambda,P,Q}\,.
  \label{eq:qft}
\end{equation}
It records the matrix entries of $g$ in every irrep. For an abelian group
every irrep has dimension one, and Eq.~\eqref{eq:qft} reduces to the
familiar list of Fourier phases.

The matrix entries satisfy the Schur orthogonality relations~\cite{sagan},
\begin{equation}
  \sum_{g\in S_m}\overline{\bra P R_\lambda(g)\ket Q}\,
  \bra{P'}R_\mu(g)\ket{Q'}
  =\frac{m!}{d_\lambda}\,\delta_{\lambda\mu}\,\delta_{PP'}\,\delta_{QQ'}\,,
  \label{eq:schur}
\end{equation}
so the rows of $F_m$ in Eq.~\eqref{eq:qft} are orthonormal. By
Eq.~\eqref{eq:dimension}, $F_m$ is square, and it is therefore unitary.

In the Fourier basis, left multiplication acts only on $P$. Since
$R_\lambda(hg)=R_\lambda(h)R_\lambda(g)$, Eq.~\eqref{eq:qft} gives
\begin{equation}
  F_m\,L(h)\,F_m^\dagger
  =\bigoplus_{\lambda}\big(R_\lambda(h)\otimes I_{d_\lambda}\big)\,,
  \label{eq:left}
\end{equation}
where $R_\lambda(h)$ acts on $P$ and $I_{d_\lambda}$ on $Q$. For fixed
$\lambda$ and $Q$, the vectors $\ket{\lambda,P,Q}$ span one copy of the
irrep $\lambda$, so $F_m$ is a basis of the kind described in
Section~\ref{sec:regular}. Equation~\eqref{eq:left} is the only action of
permutations on the Fourier register that the later circuits use.

\subsection{Young diagrams and standard Young tableaux}
\label{sec:young}

The basis in Eq.~\eqref{eq:qft} is not unique, and we use the basis of
standard Young tableaux, which we now describe~\cite{sagan}. The irreps of
$S_m$ are labeled by partitions of $m$. A \emph{partition} $\lambda$ of $m$
is a nonincreasing sequence of positive integers that sum to $m$,
\begin{equation}
  \lambda=(\lambda_1\ge\lambda_2\ge\cdots\ge\lambda_\ell)\,,
  \qquad
  \sum_{j=1}^{\ell}\lambda_j=m\,,
\end{equation}
written $\lambda\vdash m$. Its \emph{Young diagram} has $\lambda_j$
left-aligned boxes in row $j$. For $m=3$,
\[
(3):\ \symshape\qquad(2,1):\ \mixedshape\qquad(1^3):\ \altshape\,,
\]
which label the trivial irrep, the two-dimensional irrep of
Eq.~\eqref{eq:s3blocks}, and the sign irrep.

A \emph{standard Young tableau} of shape $\lambda$ is a filling of the Young
diagram of $\lambda$ with $1,\ldots,m$, each used once, such that the entries
increase along every row and down every column. For shape $(2,1)$ there are
two,
\begin{equation}
  \firsttableau\qquad\text{and}\qquad\secondtableau\,.
  \label{eq:tableaux21}
\end{equation}
The dimension $d_\lambda$ is the number of standard Young tableaux of shape
$\lambda$, and the irrep $\lambda$ has an orthonormal basis $\{\ket P\}$
labeled by them.

This basis is adapted to the chain $S_1\subset S_2\subset\cdots\subset S_m$,
where we regard $S_{m-1}$ as the subgroup of $S_m$ that fixes $m$. Let $P$ be
a standard tableau of shape $\lambda\vdash m-1$ and $a$ a box that can be
added to $\lambda$, and write $P+a$ for the tableau of shape $\lambda+a$
obtained by placing $m$ in $a$. Every standard tableau with $m$ boxes is of
this form, and for $h\in S_{m-1}$,
\begin{equation}
  R_{\lambda+a}(h)\ket{P+a}
  =\sum_{P'}\bra{P'}R_\lambda(h)\ket P\,\ket{P'+a}\,.
  \label{eq:branching}
\end{equation}
A permutation that fixes $m$ thus leaves the box of $m$ in place and acts on
the remaining entries by the irrep of the smaller diagram. Iterating
Eq.~\eqref{eq:branching} down to $S_1$ splits the irrep $\lambda$ into
one-dimensional pieces, one for each way of growing the diagram of
$\lambda$ one box at a time. Recording the step at which each box is added
gives the tableau $P$, and $\ket P$ is a unit vector in the corresponding
piece. The two tableaux in Eq.~\eqref{eq:tableaux21} correspond to growing
$(2,1)$ from $(2)$ and from $(1^2)$. The signs of the $\ket P$ are fixed by
Young's orthogonal form in Section~\ref{sec:yof}.

We use the same standard tableaux to label the $d_\lambda$ copies of
$\lambda$ in Eq.~\eqref{eq:qft}. From now on, $P$ and $Q$ denote standard
tableaux of the same shape, and we write $\ket{P,Q}$ for
$\ket{\lambda,P,Q}$, since the tableaux determine $\lambda$. We follow the
conventions of Ref.~\cite[Section~2]{bgo}.

\subsection{Young's orthogonal form}
\label{sec:yof}

In the basis of standard tableaux, each adjacent transposition $\sigma_i$
acts by an explicit rule. The \emph{content} of the box in row $r$ and column
$c$ of a Young diagram is $c-r$, so boxes on the same diagonal have the same
content. We write $c_P(i)$ for the content of the box that contains $i$ in
the tableau $P$, and
\begin{equation}
  \Delta_P(i)=c_P(i+1)-c_P(i)\,.
\end{equation}
\emph{Young's orthogonal form} is
\begin{equation}
  R_\lambda(\sigma_i)\ket P
  =\frac{1}{\Delta_P(i)}\ket P
  +\sqrt{1-\frac{1}{\Delta_P(i)^2}}\,\ket{\sigma_iP}\,,
  \label{eq:young}
\end{equation}
where $\sigma_iP$ is the filling obtained from $P$ by exchanging $i$ and
$i+1$. If $i$ and $i+1$ lie in the same row of $P$, then $\Delta_P(i)=1$ and
$\sigma_i$ acts as $+1$. If they lie in the same column, then
$\Delta_P(i)=-1$ and $\sigma_i$ acts as $-1$. In both cases the second term
of Eq.~\eqref{eq:young} vanishes. Otherwise $\sigma_iP$ is again a standard
tableau, $|\Delta_P(i)|\ge2$, and $\sigma_i$ acts on the span of $\ket P$
and $\ket{\sigma_iP}$ as a reflection. The action of $\sigma_i$ depends only
on the rows and columns of the entries $i$ and $i+1$.

For the first tableau in Eq.~\eqref{eq:tableaux21}, the entries $1$ and $2$
lie in the same row, so $\sigma_1$ acts as $+1$. The entries $2$ and $3$ have
contents $1$ and $-1$, so $\Delta_P(2)=-2$ and
\begin{equation}
  R_{(2,1)}(\sigma_2)\,\firsttableau
  =-\frac12\,\firsttableau+\frac{\sqrt3}{2}\,\secondtableau\,.
\end{equation}
Together with the second tableau, this gives the $2\times2$ blocks of
Eq.~\eqref{eq:s3blocks}. For the one-row diagram $(m)$, every $\sigma_i$
acts as $+1$, which is the trivial irrep. For the one-column diagram $(1^m)$,
every $\sigma_i$ acts as $-1$, which is the sign irrep.

\section{The Beals Induction Circuit}
\label{sec:beals}

We review the known Fourier induction map, the preparation
and representation circuits of Bruinsma, Grinko, and
Ozols (BGO)~\cite{bgo}, and their account of Beals' sequential construction~\cite{beals}. We describe their general construction using the cycle representatives below.

\subsection{The target unitary}\label{sec:target}

Let $P,Q$ be standard tableaux of common shape
$\lambda\vdash m-1$. For an addable box $a$, write $P+a,Q+a$
for the tableaux obtained by placing $m$ in that box.
The known induction map is~\cite{beals,bgo}
\begin{equation}\label{eq:induction}
\begin{aligned}
&\ket j\ket{\lambda,P,Q} \to \sum_a\sqrt{\frac{d_{\lambda+a}}{m d_\lambda}}\,
\ket{\lambda+a}\otimes
\bigl(R_{\lambda+a}((j,\ldots,m))\otimes I\bigr)
\ket{P+a,Q+a}.
\end{aligned}
\end{equation}
The sum runs over addable boxes, and the Plancherel growth
weights satisfy
\begin{equation}\label{eq:weights}
\sum_a\frac{d_{\lambda+a}}{m d_\lambda}=1.
\end{equation}

Note induction map~\eqref{eq:induction} changes the right tableau only by
placing $m$ in the box $a$.
We therefore leave $Q$ unchanged during the step
and add the new box to it at the end. To know which box was added, we keep a
copy of the original shape $\lambda$ in an auxiliary register. We write $\mu$
for the working shape, so that $\mu=\lambda$ initially and $\mu=\lambda+a$
once the new box has been added. At the start of the step, $\lambda$ is copied from $\mu$. At the end, the box
$\mu-\lambda$ is added to $Q$, and $\lambda$ is uncomputed from $Q$, whose
entries $1,\ldots,m-1$ have shape $\lambda$. Each of these operations uses
$\widetilde O(m)$ gates. We call the operations at the end the
\emph{common completion} of the step. They are the same for every
construction below, and are applied once, after the digit has been erased.

The registers holding $\lambda$ and $Q$ are left out of the kets below. We
write the remaining registers as $\ket j\ket{\mu,P,a}$, where $j$ is the
digit, $\mu$ is the working shape, $P$ records the entries $1,\ldots,m-1$ of
the left tableau, and $a$ stores the row and column of the entry $m$, with
$a=0$ when there is no entry $m$. The pair $\ket{P,a}$ thus encodes the
tableau $\ket{P+a}$. We label the digit register by $T$.  Our goal is now to construct the unitary $U_m$, such that
\begin{equation}\label{eq:left-induction}
U_m\ket j\ket{\mu,P,0}
=
\ket0\sum_a\sqrt{\frac{d_{\mu+a}}{m d_\mu}}\,
\ket{\mu+a}\otimes
R_{\mu+a}((j,\ldots,m))\ket{P,a}.
\end{equation}

\subsection{Circuit primitives}
\label{sec:circuit-primitives}

BGO provide the following two unitary circuits. Both
leave the right tableau and the copy of $\lambda$ unchanged.

\begin{figure}[h]
\centering
\begin{quantikz}[column sep=0.35cm]
\lstick{$\ket{j}_T$} & \gate{1\le j\le 3}\vqw{1} & \gate{1\le j\le 2}\vqw{1} & \gate{j=1}\vqw{1} & \\
\lstick{$\ket{\mu,P,a}$} & \gate{R(\sigma_3)} & \gate{R(\sigma_2)} & \gate{R(\sigma_1)} &
\end{quantikz}
\caption{The operation
$\Move$ at level $m=4$.  }
\label{fig:move-ladder}
\end{figure}
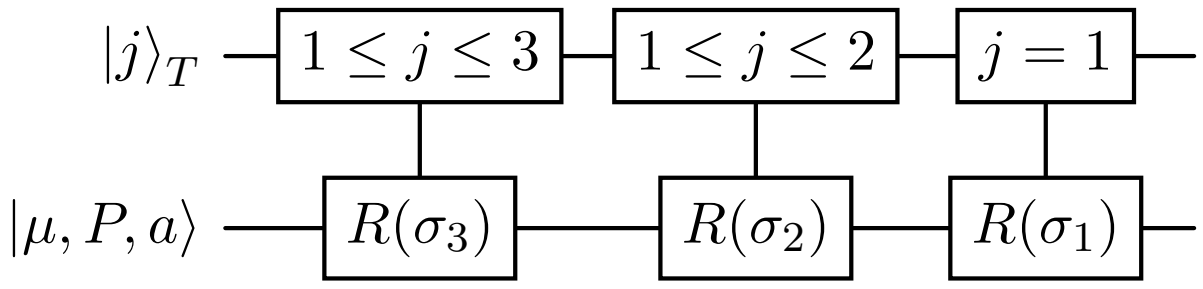

\begin{enumerate}
\item The circuit $\Grow$ prepares the new left entry:
\begin{equation}\label{eq:grow}
\Grow\ket{\mu,P,0}
=\sum_a\sqrt{\frac{d_{\mu+a}}{m d_\mu}}\,
\ket{\mu+a,P,a}.
\end{equation}
This equation specifies the action on initialized inputs.
BGO's unitary circuit computes the growth amplitudes
and prepares a superposition of rows for the
new entry. Reversible arithmetic computes its column
and updates the working shape to $\mu+a$
\cite[Appendix~A.2.1]{bgo}. The earlier left entries are
unchanged: the circuit does not act on the register $P$, so
Eq.~\eqref{eq:grow} holds for every state of that register. Running the circuit backward reverses this
preparation, including its coordinate and shape updates.

\item The circuit $\Move$ applies the representation matrix of the
coset representative selected by the digit register. Every cycle in
Eq.~\eqref{eq:cycle} is a suffix of the same product
$\sigma_1\sigma_2\cdots\sigma_{m-1}$, so we define $\Move$ as the ladder
that, for $i=m-1,m-2,\ldots,1$, applies $R(\sigma_i)$ to the tableau
registers controlled on $1\le j\le i$ (Fig.~\ref{fig:move-ladder}). Each
condition is computed by a comparator into a flag qubit with $O(\log m)$
gates and uncomputed. Hence $\Move$ is block diagonal in the digit,
\begin{equation}\label{eq:move}
  \Move=\sum_{j}\ket j\!\bra j_T\otimes\Move_j\,,\qquad
  \Move_j\ket{\mu,P,a}=\ket\mu\otimes R_\mu((j,\ldots,m))\ket{P,a}
\end{equation}
for $1\le j\le m$, whenever $P+a$ is a standard tableau of shape $\mu$,
and $\Move_j=I$ for $j=0$ and for $j>m$.
The block $\Move_{j'}$ is the circuit of BGO~\cite[Appendix~A.2.3]{bgo}:
it is $\Move$ with the digit replaced by the classical constant $j'$, so
the comparators reduce to the fixed choice of applying $\sigma_i$ exactly
when $j'\le i$. Both $\Move$ and $\Move_{j'}$ use $\widetilde O(m)$ gates.
The representation acts jointly on $P$ and $a$, producing
the same shape $\mu$. Thus it can change both the earlier
entries and the position of $m$, while preserving the working shape.
\end{enumerate}

Preparing the new entry and then applying $\Move$ gives a direct first
attempt at $U_m$,
\begin{equation}\label{eq:forward-pass}
U_{m,\rm forward}=\Move\,(I_T\otimes\Grow)\,.
\end{equation}

For each valid input,
\begin{equation}\label{eq:before-mix}
\begin{aligned}
&U_{m,\rm forward}
\bigl(\ket j\ket{\mu,P,0}\bigr)
=\ket j\sum_a\sqrt{\frac{d_{\mu+a}}{m d_\mu}}\,
\ket{\mu+a}
\otimes R_{\mu+a}((j,\ldots,m))\ket{P,a}.
\end{aligned}
\end{equation}
The tableau transformation is correct, but the digit
$\ket j$ remains. On a superposition of inputs, it is
generally entangled with the tableaux, so discarding it
does not implement the desired unitary. BGO resolve this by erasing the digit values sequentially.

\subsection{Beals' sequential construction}

Beals' construction processes the $m$ possible coset digits one at a
time~\cite[Thm.~4.4]{bgo}. Write $C_0(V)$ for the operation that applies
$V$ to the tableau registers when the digit register is $0$. At stage
$j'$, let $\mathsf{Erase}_{j'}$ exchange the digits $j'$ and $0$ when the
tableau registers are in their initialized subspace ($\mu=\lambda$ and
$a=0$)~\cite[Eq.~(35)]{QFTToolbox}. The stages are applied in the order
$j'=1,\ldots,m$, with
\begin{equation}\label{eq:beals-stage}
  W_{j'} =
  C_0(\Move_{j'}\Grow)\;\mathsf{Erase}_{j'}\;
  C_0(\Grow^\dagger\Move_{j'}^\dagger).
\end{equation}

To read Eq.~\ref{eq:beals-stage}, first consider an input with digit
$j'$. The inverse operations are skipped because the digit is nonzero.
$\mathsf{Erase}_{j'}$ then changes the digit to $0$, enabling the two
forward operations. First, $\Grow$ extends the left tableau by one box
in the weighted superposition of Eq.~\eqref{eq:grow}. Then $\Move_{j'}$
applies the representation of the $j'$th coset representative to the
extended tableau. This gives the output of Eq.~\eqref{eq:left-induction}
with the digit erased.

The inverse operations handle digits erased at earlier stages. On
such a branch the digit is already $0$, so the circuit first applies
$\Move_{j'}^\dagger$ and then $\Grow^\dagger$. Since distinct coset
digits have orthogonal output subspaces, these operations take the
earlier output to a state orthogonal to the initialized subspace.
The exchange therefore fixes it, and the forward operations restore
the earlier output~\cite[Lemma~4.1 and Thm.~4.2]{QFTToolbox}. Digits
still awaiting their stage pass through unchanged.

Although only one stage changes a given basis input, the circuit
contains all $m$ stages. Each uses a constant number of controlled
growth and move operations. A growth operation costs
$\widetilde O(m)$ gates, and a move costs $\widetilde O(m)$ gates
because it uses at most $m-1$ adjacent transpositions. The digit
exchange also fits within this bound. Thus level $m$ costs
$\widetilde O(m^2)$ gates~\cite[Lemma~4.5]{bgo}, giving
$\sum_{m=2}^n \widetilde O(m^2)=\widetilde O(n^3)$ gates for the
full transform.

\section{Fourier Induction by Oblivious Amplitude Amplification}
\label{sec:exact}

BGO's $m$ sequential stages can be viewed as coherent passes one for each possible coset label. We replace this sweep by $O(\sqrt m)$ applications of an attempt circuit and its inverse, using oblivious amplitude
amplification~\cite{Berry2014}.
In this section, we describe our construction in detail and analyze its resource complexity, thereby proving our main Theorem~\ref{cor:intro-qft}.

\subsection{The attempt}
\label{sec:registers}

The digit is erased by a fixed operation on the register $T$. Let
\begin{equation}\label{eq:km}
k_m=\left\lceil\frac{\pi}{4\arcsin(1/\sqrt m)}-\frac12\right\rceil,
\qquad \theta_m=\frac{\pi}{4k_m+2},
\end{equation}
so that $(2k_m+1)\theta_m=\pi/2$ and $\sin\theta_m\le1/\sqrt m$, and let
$\Mix$ be any unitary on $T$ whose inverse prepares
\begin{equation}\label{eq:mix}
\Mix^\dagger\ket0_T
=\sqrt{1-m\sin^2\theta_m}\,\ket0_T
+\sin\theta_m\sum_{j=1}^{m}\ket j_T.
\end{equation}

Then $\bra0\Mix\ket j=\sin\theta_m$ for every digit $1\le j\le m$: $\Mix$
sends each digit to $\ket0$ with the same amplitude. If
$\sin\theta_m=1/\sqrt m$, $\Mix^\dagger$ prepares the uniform superposition
over the digits. The slightly smaller amplitude is the standard
choice~\cite[Section~2.1]{Brassard2002} for which a whole number of
amplification rounds ends exactly on the target. $\Mix$ can be implemented
with $O(\log m)$ gates (Appendix~\ref{sec:encoding}), so one forward pass
followed by $\Mix$ costs $\widetilde O(m)$ gates.

Let $\Pi_{\rm success}=\ket0\!\bra0_T$ select the erased-digit component.
After the forward pass and $\Mix$,
\begin{equation}\label{eq:induction-block}
\begin{aligned}
&\Pi_{\rm success}(\Mix\otimes I)U_{m,\rm forward}
\ket j\ket{\mu,P,0}\\
&\quad=\sin\theta_m\,\ket0_T
\sum_a\sqrt{\frac{d_{\mu+a}}{m d_\mu}}\,
\ket{\mu+a}\otimes R_{\mu+a}((j,\ldots,m))\ket{P,a}.
\end{aligned}
\end{equation}
The right-hand side is the desired left-tableau output
with digit $0$ and overall amplitude $\sin\theta_m$.
The remaining component has nonzero digit, norm
$\cos\theta_m$, and is orthogonal to the desired $\ket{0}$ output.
One cannot simply measure the digit and retry on failure: a failed
outcome leaves the tableaux entangled with a nonzero digit, and the unknown
input cannot be recovered. The amplification below avoids measurement
altogether.

\begin{figure}[h]
\centering
\begin{tikzpicture}[scale=2.6,>={Stealth[length=2mm]}]
\draw[->] (0,0)--(1.25,0) node[right]{$\ket{\rm fail}$};
\draw[->] (0,0)--(0,1.25) node[above]{$\ket0_T\ket{\Phi}$ (success)};
\draw[->,thick,navy] (0,0)--(18:1) node[right]{$U_{m,\rm attempt}\ket\psi$};
\draw[->,thick,navy] (0,0)--(54:1) node[right]{$W_mU_{m,\rm attempt}\ket\psi$};
\draw[->,thick,navy,dashed] (0,0)--(90:1) node[left]{$W_m^2U_{m,\rm attempt}\ket\psi$};
\draw (0.35,0) arc (0:18:0.35);
\node at (9:0.47) {$\theta_m$};
\draw (18:0.6) arc (18:54:0.6);
\node at (36:0.72) {$2\theta_m$};
\end{tikzpicture}
\caption{The plane of oblivious amplitude amplification for one input
$\ket\psi=\ket j\ket{\mu,P,0}$, drawn for $k_m=2$. The attempt starts at angle
$\theta_m$ from the failure direction, and each round $W_m$
(Theorem~\ref{thm:exact-step}) rotates it by $2\theta_m$. After $k_m$ rounds
the angle is $(2k_m+1)\theta_m=\pi/2$. The plane is the same for every input
up to the labels of its axes, which is why the procedure works on
superpositions.}
\label{fig:rotation}
\end{figure}
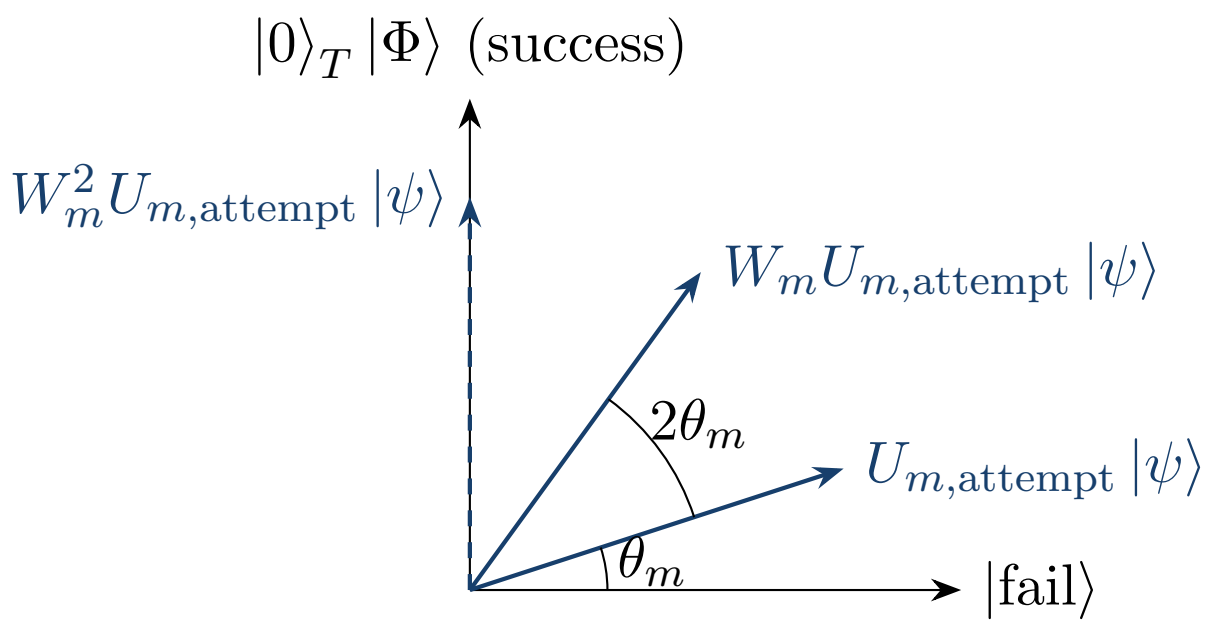

Amplitude amplification works by repeated \emph{reflections}, which multiply
one subspace by $-1$ and leave its orthogonal complement unchanged. Let
$\Pi_{\rm attempt}$ project onto the outputs of the attempt on valid inputs;
it is defined precisely in Section~\ref{sec:amplification}. For each input,
the output of the attempt and its success component span a plane, in which
the output makes the angle $\theta_m$ with the failure direction. The product
$-(I-2\Pi_{\rm attempt})(I-2\Pi_{\rm success})$ rotates this plane by
$2\theta_m$ towards the success direction (Fig.~\ref{fig:rotation}), so $k_m$
rounds reach the successful output.

\subsection{Verification and amplification}
\label{sec:amplification}
For shorthand, we define
\begin{align}
    U_{m,\rm attempt} = (\Mix\otimes I)U_{m,\rm forward}
\end{align}
and we define an input register test $\Pi_{\rm in}$, which projects onto states satisfying
\begin{equation}\label{eq:tests}
1\le j\le m,\qquad \mu=\lambda,\qquad a=0,\qquad \text{work}=0.
\end{equation}
Shape comparison costs $\widetilde O(m)$ gates in BGO's encoding
\cite[Appendix~A.2.2]{bgo}; the other tests cost $O(\log m)$. Each
reflection is implemented by computing the tests into a flag qubit, applying
$Z$ to the flag, and uncomputing. Any workspace qubit of $\Grow$ that is not
guaranteed to return to $\ket0$ must be included in the test ``work${}=0$'';
the proof of Lemma~\ref{lem:two-actions} relies on it. Appendix~\ref{sec:encoding}
gives an encoding in which these tests reduce to a test of a flag qubit and one register. Note, with this notation $\Pi_{\rm attempt} = U_{m,\rm attempt}\Pi_{\rm in}U_{m,\rm attempt}^\dagger$.

\begin{lemma}[Forward block and reverse action]
\label{lem:two-actions}
For every initialized basis input $\ket j\ket{\mu,P,0}$,
\begin{equation}\label{eq:forward}
\bigl\|\Pi_{\rm success}U_{m,\rm attempt}\ket j\ket{\mu,P,0}\bigr\|^2
=\sin^2\theta_m,
\end{equation}
and
\begin{equation}\label{eq:reverse}
\begin{aligned}
&\Pi_{\rm in}U_{m,\rm attempt}^\dagger\Pi_{\rm success}U_{m,\rm attempt}
\ket j\ket{\mu,P,0}\\
&\quad=\sin^2\theta_m\,\ket j\ket{\mu,P,0}.
\end{aligned}
\end{equation}
\end{lemma}

\begin{proof}
Let $V_{\rm in}$ be the span of the initialized basis inputs
$v=\ket j\ket{\mu,P,0}$, with $1\le j\le m$, $\mu=\lambda$, $P$ a standard
tableau of shape $\lambda$, and clean workspace. For such $v$,
Eqs.~\eqref{eq:induction-block} and~\eqref{eq:mix} give
\begin{equation}\label{eq:attempt-split}
U_{m,\rm attempt}\,v=\sin\theta_m\ket0_T\ket{\Phi_v}+\cos\theta_m\ket{\perp_v},
\end{equation}
where $\ket0_T\ket{\Phi_v}=U_m v$ is the normalized output of
Eq.~\eqref{eq:left-induction} and $\ket{\perp_v}$ has a nonzero digit. This
gives Eq.~\eqref{eq:forward}. The proof of Eq.~\eqref{eq:reverse} has two
steps.

\emph{Step 1: the register tests accept only valid
inputs.} We show that
$\Pi_{\rm in}U_{m,\rm attempt}^\dagger\ket0_T\ket{\Phi_v}\in V_{\rm in}$.
The test $\Pi_{\rm in}$ does not check that $P$ is a standard tableau, so we
check that no other component can pass it. $\Mix^\dagger$ maps $\ket0_T$ to
the digit $0$, which $\Pi_{\rm in}$ rejects, and to the digits
$j'=1,\ldots,m$. For each of these, $\Move_{j'}^\dagger$ maps $\ket{\Phi_v}$
to a superposition of states $\ket{\lambda+b,P',a'}$, where $b$ is a box
added by $\Grow$ and $P'+a'$ is a standard tableau of shape $\lambda+b$,
because $\Move$ preserves the working shape. The copy of $\lambda$ and $Q$
are unchanged. Now
$\Pi_{\rm in}\Grow^\dagger=(\Grow\,\Pi_{\rm in})^\dagger$, and since
$\Grow$ does not act on $P$, it maps the initialized state
$\ket{\lambda,P,0}$ to
$\sum_a\sqrt{d_{\lambda+a}/(m d_\lambda)}\,\ket{\lambda+a,P,a}$ for every
basis state $P$. The component of $\ket{\lambda+b,P',a'}$ that passes the
test is therefore
\[
\sum_{P}\ket{\lambda,P,0}\,
\bigl(\bra{\lambda,P,0}\Grow^\dagger\bigr)\ket{\lambda+b,P',a'}
=\delta_{a',b}\,\sqrt{\frac{d_{\lambda+b}}{m d_\lambda}}\;\ket{\lambda,P',0}.
\]

It vanishes unless $a'=b$, and then $P'$ is a standard tableau of shape
$\lambda$. Every accepted component is consequently a valid original input
with clean workspace.


\emph{Step 2: the accepted component is
$\sin^2\theta_m\,v$.} For basis inputs $v,w\in V_{\rm in}$,
Eq.~\eqref{eq:attempt-split} gives
\[
\bra w U_{m,\rm attempt}^\dagger\Pi_{\rm success}U_{m,\rm attempt}\ket v
=\sin^2\theta_m\braket{\Phi_w|\Phi_v}
=\sin^2\theta_m\braket{w|v}.
\]

The last equality holds because the induction map~\eqref{eq:induction} is an
isometry: it is $F_m$ composed with the relabelling
$\ket j\ket h\mapsto\ket{(j,\ldots,m)h}$ and with $F_{m-1}^\dagger$. In
particular, outputs with different digits are orthogonal. By Step~1, the
left-hand side of Eq.~\eqref{eq:reverse} lies in $V_{\rm in}$, and its overlap
with every basis vector $w$ of $V_{\rm in}$ is $\sin^2\theta_m\braket{w|v}$.
It is therefore $\sin^2\theta_m\,v$, which is Eq.~\eqref{eq:reverse}.
\end{proof}

\begin{theorem}[Amplified induction step]
\label{thm:exact-step}
Let
\[
\begin{aligned}
W_m={}&-U_{m,\rm attempt}(I-2\Pi_{\rm in})U_{m,\rm attempt}^\dagger(I-2\Pi_{\rm success}).
\end{aligned}
\]
For every initialized basis input $\ket j\ket{\mu,P,0}$
at level $m\ge2$,
\begin{equation}\label{eq:exact-step}
\begin{aligned}
&W_m^{k_m}(\Mix\otimes I)U_{m,\rm forward}
\ket j\ket{\mu,P,0}\\
&\quad=\ket0_T\sum_a\sqrt{\frac{d_{\mu+a}}{m d_\mu}}\,
\ket{\mu+a}\otimes R_{\mu+a}((j,\ldots,m))\ket{P,a}.
\end{aligned}
\end{equation}
Thus the digit is erased and the normalized induction
output is obtained. This implements $U_m$.
The circuit uses $k_m+1$ applications of $U_{m,\rm attempt}$ and
$k_m$ applications of $U_{m,\rm attempt}^\dagger$, with
\begin{equation}\label{eq:query-count}
2k_m+1\le\frac{\pi}{2}\sqrt m+2.
\end{equation}
\end{theorem}

\begin{proof}
Lemma~\ref{lem:two-actions} gives the two-dimensional
rotation of standard oblivious amplitude amplification
\cite{Berry2014}. For each basis input $\ket j\ket{\mu,P,0}$, the forward
state and its normalized digit-zero projection span an
invariant plane with initial success angle $\theta_m$.
Each application of $W_m$ increases that angle by
$2\theta_m$. After $k_m$ rounds it is
$(2k_m+1)\theta_m=\pi/2$, proving \eqref{eq:exact-step}.
There is one initial application of $U_{m,\rm attempt}$ and one
application each of $U_{m,\rm attempt}^\dagger$ and $U_{m,\rm attempt}$
per round, and
\[
2k_m+1\le\frac{\pi}{2\arcsin(1/\sqrt m)}+2
\le\frac{\pi}{2}\sqrt m+2.
\]
\end{proof}

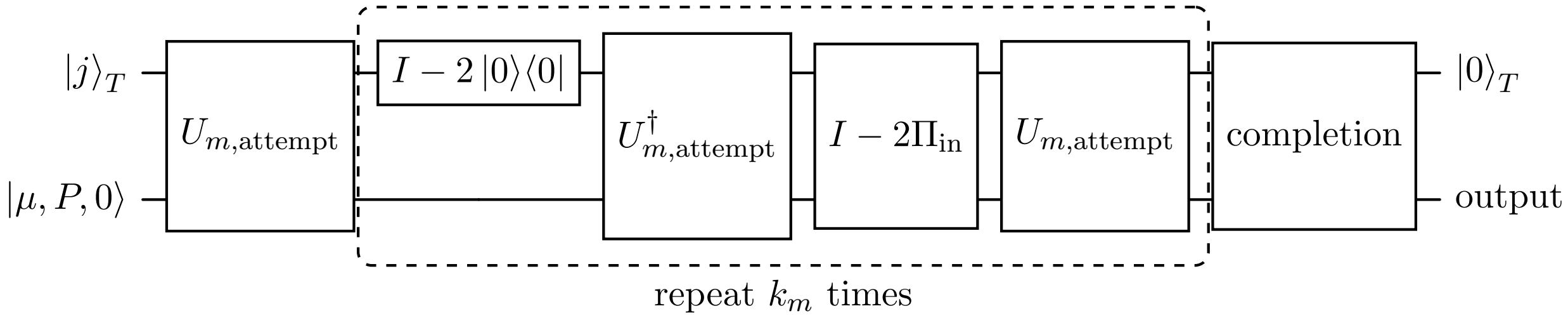
\begin{figure}[h]
\centering
\begin{quantikz}[column sep=0.25cm]
\lstick{$\ket{j}_T$} & \gate[2]{U_{m,\rm attempt}} & \gate{I-2\ket0\!\bra0}\gategroup[2,steps=4,style={dashed,rounded corners,inner xsep=2pt},label style={label position=below,anchor=north,yshift=-0.2cm}]{repeat $k_m$ times} & \gate[2]{U_{m,\rm attempt}^\dagger} & \gate[2]{I-2\Pi_{\rm in}} & \gate[2]{U_{m,\rm attempt}} & \gate[2]{\text{completion}} & \rstick{$\ket0_T$}\\
\lstick{$\ket{\mu,P,0}$} & & & & & & & \rstick{output}
\end{quantikz}
\caption{One level of the construction. $U_{m,\rm attempt}$ consists of
$\Grow$, the ladder of Fig.~\ref{fig:move-ladder}, and $\Mix$. Each round
is $W_m$ of Theorem~\ref{thm:exact-step}; its overall sign is a global
phase. The registers $\lambda$, $Q$ and the workspace are not drawn.
$I-2\Pi_{\rm in}$ acts on $T$, $\mu$, $\lambda$, $a$ and the workspace.}
\label{fig:level}
\end{figure}

Both sides of Eq.~\eqref{eq:exact-step} are linear in the input, so the
identity holds for every superposition of initialized inputs. In particular,
it holds for the output $F_{m-1}$ of the previous level, which is the reason
for using the oblivious form of amplitude amplification. The full circuit of
one level is shown in Fig.~\ref{fig:level}.

Each application of $U_{m,\rm attempt}$ or $U_{m,\rm attempt}^\dagger$
costs $\widetilde O(m)$,
and each reflection costs at most $\widetilde O(m)$. The induction
step, including the common completion, therefore uses
$\widetilde O(m^{3/2})$ gates.
Applying the steps gives $F_n$ with
$\widetilde O(n^{5/2})$ gates overall, subject to the
precision accounting in the resource analysis. The exact
identities above assume ideal preparations and rotations.

\subsection{Counting rotations}
\label{sec:rotation-count}

The cost of the circuit can be separated from the way its rotations are
implemented. By Eq.~\eqref{eq:young}, $R(\sigma_i)$ acts on each pair of
tableaux $P,\sigma_iP$ as a two-level reflection, which up to Clifford gates
is a rotation by the angle $2\arcsin(1/|\Delta_P(i)|)$, and as $\pm1$ on the
remaining tableaux. We call one
application of $R(\sigma_i)$ to the tableau registers, together with its implementation controlled on a digit register,
a \emph{Young rotation}. Since the entries $1$ and $2$ always lie in the same
row or the same column, $R(\sigma_1)$ is a sign and is not counted, so
$\Move$ at level $m$ consists of $m-2$ Young rotations (the gates
$R(\sigma_3)$ and $R(\sigma_2)$ in Fig.~\ref{fig:move-ladder}, where $m=4$),
and level $2$ uses none.

\begin{theorem}[Rotation count]
\label{thm:rotation-count}
The circuit for $F_n$ obtained by applying Theorem~\ref{thm:exact-step} at
the levels $m=2,\ldots,n$ uses
\begin{equation}\label{eq:rotation-count}
N_{\rm rot}(n)=\sum_{m=2}^{n}(2k_m+1)(m-2)\;\le\;\frac\pi5\,n^{5/2}+n^2
\end{equation}
Young rotations, counting those in the inverse attempts. Suppose that every
operation of the circuit is replaced by a unitary, with $C_{\rm rot}$ gates
for each Young rotation and $C_{\rm rest}$ gates in total for the remaining
operations, and that the distances of these unitaries from the ideal
operations, in operator norm, sum to at most $\epsilon$. Then for every
permutation $g$ the output and workspace is within $\epsilon$ of $F_n\ket g \otimes \ket{0}_{\rm work}$, and the circuit has gate-count
\begin{equation}\label{eq:rotation-cost}
N_{\rm rot}(n)\,C_{\rm rot}+C_{\rm rest}
\end{equation}
\end{theorem}
\begin{proof}
Level $m$ applies $U_{m,\rm attempt}$ or its inverse $2k_m+1$ times
(Theorem~\ref{thm:exact-step}), each with one $\Move$, which gives the sum in
Eq.~\eqref{eq:rotation-count}. By Eq.~\eqref{eq:query-count} it is at most
$\sum_{m=2}^n(\frac\pi2\sqrt m+2)(m-2)
=\frac\pi5n^{5/2}+n^2-\frac{5\pi}{12}n^{3/2}+O(n)$, which is below
$\frac\pi5n^{5/2}+n^2$ for every $n\ge2$. With ideal
operations the circuit is a product of unitaries that maps every valid input
to $F_n\ket g$ with all workspace returned to $\ket0$. Replacing each factor
by another unitary changes the product by at most the sum of the distances
between the factors, which gives the error bound.
Equation~\eqref{eq:rotation-cost} counts the gates.
\end{proof}

 Theorem~\ref{thm:rotation-count} reduces the resource estimate to three
questions: the cost $C_{\rm rot}$ of one Young rotation at an accuracy of
about $\epsilon/N_{\rm rot}(n)$, the cost $C_{\rm rest}$ of the
remaining operations, and the number of qubits. With a direct application of the $\Grow$ and $\Move$
circuits of BGO, $C_{\rm rot}=O(\poly\log (n/\epsilon))$ and
$C_{\rm rest}=O(n^{5/2}\poly\log (n/\epsilon))$. 
By making a minor modification which we outline in
Appendix~\ref{sec:resources} (choosing a different output encoding), $C_{\rm rest}= O(n^2\poly\log (n/\epsilon))$, which gives us a gate
count of $\frac\pi5\,n^{5/2}\,C_{\rm rot}$ at leading order in $n$. 
This completes the proof of Theorem~\ref{cor:intro-qft}.

\section{Discussion and Outlook}
\label{sec:discussion}

We have given an explicit circuit for the quantum Fourier transform over $S_n$ with $\widetilde O(n^{5/2})$ one- and two-qubit gates.
Our construction keeps the inductive structure of Beals and, at each level $m$, replaces the $m$ sequential stages that erase the coset digit by exact oblivious amplitude amplification~\cite{Berry2014,Brassard2002}.
Since every digit value is reset with the same amplitude, $O(\sqrt m)$ rounds erase the digit exactly on every superposition of inputs, and each level costs $\widetilde O(m^{3/2})$ gates instead of $\widetilde O(m^2)$.
The resulting circuit is below the $\widetilde O(n^3)$ gates of the best known implementation~\cite{bgo}. The only source of approximation error comes from numerical errors in floating point computation of the rotation angles at each successive inductive step.
A similar square-root saving in the erasure step was found for the quantum character transform~\cite{RathoreZhou2026}, the restriction of $F_n$ to class functions.

Towards implementation, we also bounded the resources of a concrete implementation (Appendix~\ref{sec:resources}).
At leading order, the gate count is $\frac\pi5n^{5/2}$ times the cost of one
Young rotation. Nearly all of the cost is the reversible arithmetic that
computes rotation angles: the angles $\arcsin(1/|\Delta|)$ of the Young
rotations for large $n$, and the angles of $\Grow$ for $n\lesssim10^2$.
Applying a rotation once its angle is known is cheap by comparison, so
cheaper coherent arithmetic to compute these angles (e.g. $\arcsin$), or a way to avoid computing
them, would lower the cost of $F_n$ almost proportionally. The circuit uses $\frac32n \log_2 n$ qubits at leading order, within a factor $3/2$ of the minimum needed to store a permutation.
The accompanying repository reports these counts for any $n$, so resource estimates for $F_n$ and for the algorithms that use it~\cite{BravyiGossetHavlicekSchatzki2025,LaroccaHavlicek2025,Krovi_2019,burchardt2025highdimensionalquantumschurtransforms} can be read off easily. For example, sample-optimal tomography~\cite{pelecanos_2026} of states on $5$ to $16$ qubits can use roughly $n\approx10^4$ to $10^6$ copies, the range of Table~\ref{tab:resources} in Appendix~\ref{sec:resources}.

It would be interesting to see whether the asymptotic gate count can be reduced further. The dominant factor is the the angle arithmetic of the $\Move$ ladder, which applies $m-2$ Young rotations in each of the $2k_m+1\le\frac\pi2\sqrt m+2$ attempts at level $m$, so reducing either the number of attempts or the length of the ladder would lower the leading term of Theorem~\ref{thm:rotation-count}. We have also not optimized the depth of the circuit, in which the Young rotations of each ladder and the levels are applied in sequence.

Another natural question is whether our construction extends to other finite groups. The amplification uses that each induction step leaves a digit labeling a coset of the smaller group, and that $\Mix$ resets every digit value with the same amplitude. Groups with a chain of subgroups and adapted bases~\cite{MooreRockmoreRussell2006}, such as the wreath products $\mathbb Z_k\wr S_n$, are natural candidates, and for a step with $N$ cosets the erasure would use $O(\sqrt N)$ attempts in place of $N$ sequential stages.

\section*{Acknowledgments}
This work was supported by National Science Foundation Award No.~2553619 and Department of Navy Award No.~N000142612399 issued by the Office of Naval Research.

\paragraph{Use of AI tools.} 
Generative AI tools (Claude Opus 5.5 and GPT 6.1 Sol) were used substantially in this work: in developing the construction and its proofs, in writing the accompanying software and resource estimates, and in drafting and editing the text. The authors directed the work, verified the results, improved exposition, and take full responsibility for the content of this paper.

\begin{appendices}
\addtocontents{toc}{\protect\setcounter{tocdepth}{1}}

\section{Worked example: $S_3$}
\label{app:s3}

We follow the construction of Sections~\ref{sec:beals} and~\ref{sec:exact}
for the permutation $g\in S_3$ with $g(1)=3$, $g(2)=1$, and $g(3)=2$. We
write the standard tableaux with at most three boxes as
\begin{equation}
\begin{gathered}
  T_{(1)}=\tabone\,,\qquad
  T_{(2)}=\tabrowtwo\,,\qquad
  T_{(1^2)}=\tabcoltwo\,,\\[4pt]
  T_{(3)}=\tabrowthree\,,\qquad
  A=\firsttableau\,,\qquad
  B=\secondtableau\,,\qquad
  T_{(1^3)}=\tabcolthree\,,
\end{gathered}
  \label{eq:s3-tableaux}
\end{equation}
where $A$ and $B$ are the two tableaux of Eq.~\eqref{eq:tableaux21}. For
readability we write the states with both tableaux, as in
Eq.~\eqref{eq:induction}, and leave the shape registers implicit. In the
circuit, the right tableau receives its new box at the end of each step, as
in Section~\ref{sec:target}, which does not change any amplitude below.
The digit register has two qubits, and we write its basis states with the
most significant bit first, so that $\ket2=\ket{10}$.

\subsection{Coset digits}

By Eq.~\eqref{eq:factor} at $m=3$, the digit is $j_3=g(3)=2$, and
\begin{equation}
  h=(2,3)^{-1}g=\sigma_1\,,
\end{equation}
since $h(1)=2$ and $h(2)=1$. At $m=2$, the digit is $j_2=h(2)=1$, and
Eq.~\eqref{eq:digits} reads
\begin{equation}
  g=(2,3)(1,2)=\sigma_2\sigma_1\,.
\end{equation}
The input to level $2$ is $\ket1\otimes F_1\ket{e}=\ket1\ket{T_{(1)},T_{(1)}}$.

\subsection{Level 2}

The diagram $(1)$ has two addable boxes, and both growth weights in
Eq.~\eqref{eq:weights} equal $d_{(2)}/(2d_{(1)})=d_{(1^2)}/(2d_{(1)})=1/2$.
The digit $j_2=1$ selects the cycle $(1,2)=\sigma_1$, which by
Eq.~\eqref{eq:young} acts as $+1$ on $T_{(2)}$ and as $-1$ on $T_{(1^2)}$.
Equation~\eqref{eq:induction} gives
\begin{equation}
  U_2\bigl(\ket1\ket{T_{(1)},T_{(1)}}\bigr)
  =\frac{1}{\sqrt2}\Bigl(\ket{T_{(2)},T_{(2)}}-\ket{T_{(1^2)},T_{(1^2)}}\Bigr)
  =F_2\ket{\sigma_1}\,,
  \label{eq:s3-level2}
\end{equation}
in agreement with Eq.~\eqref{eq:qft}. At $m=2$, Eq.~\eqref{eq:km} gives
$k_2=1$ and $\theta_2=\pi/6$, and Eq.~\eqref{eq:mix} reads
\begin{equation}
  \Mix^\dagger\ket0_T=\frac{1}{\sqrt2}\ket0_T+\frac12\bigl(\ket1_T+\ket2_T\bigr)\,.
\end{equation}
With $R_y(\alpha)=e^{-i\alpha Y/2}$, this state is prepared by
$R_y(\pi/3)$ on the most significant qubit, followed by
$R_y\bigl(2\arcsin(1/\sqrt3)\bigr)$ on the least significant qubit,
controlled on the most significant qubit being $0$. The first rotation gives
amplitude $1/2$ to $\ket{10}$, and the second splits the remaining amplitude
$\sqrt3/2$ into $1/\sqrt2$ on $\ket{00}$ and $1/2$ on $\ket{01}$. $\Mix$ is
the inverse of this circuit.
The digit is erased by the same amplification round as at level $3$ below.

\subsection{Level 3: forward pass}

The input to level $3$ is
\begin{equation}
  \ket\psi=\ket2\otimes F_2\ket{\sigma_1}
  =\frac{1}{\sqrt2}\,\ket2\Bigl(\ket{T_{(2)},T_{(2)}}-\ket{T_{(1^2)},T_{(1^2)}}\Bigr)\,.
\end{equation}
Each diagram with two boxes has two addable boxes. The growth weights are
$1/3$ towards $(3)$ and $(1^3)$, and $2/3$ towards $(2,1)$. Adding the box
$3$ to $T_{(2)}$ gives $T_{(3)}$ or $A$, and adding it to $T_{(1^2)}$ gives
$B$ or $T_{(1^3)}$, so
\begin{equation}
  \Grow\ket\psi
  =\frac{1}{\sqrt2}\,\ket2\Bigl(
  \sqrt{\tfrac13}\,\ket{T_{(3)},T_{(3)}}
  +\sqrt{\tfrac23}\,\ket{A,A}
  -\sqrt{\tfrac23}\,\ket{B,B}
  -\sqrt{\tfrac13}\,\ket{T_{(1^3)},T_{(1^3)}}\Bigr)\,.
\end{equation}
By Eq.~\eqref{eq:cycle}, the three digits select
\begin{equation}
  \Move_1=R(\sigma_1)R(\sigma_2)\,,\qquad
  \Move_2=R(\sigma_2)\,,\qquad
  \Move_3=I\,,
\end{equation}
so the digit $2$ applies only $\sigma_2$ to the left tableau. In
Eq.~\eqref{eq:young}, the entries $2$ and $3$ lie in the same row of
$T_{(3)}$ and in the same column of $T_{(1^3)}$, while
$\Delta_A(2)=-2$ and $\Delta_B(2)=2$, as in Section~\ref{sec:yof}. Hence
\begin{equation}
\begin{aligned}
  R(\sigma_2)\ket{T_{(3)}}&=\ket{T_{(3)}}\,,&\qquad
  R(\sigma_2)\ket A&=-\tfrac12\ket A+\tfrac{\sqrt3}{2}\ket B\,,\\
  R(\sigma_2)\ket{T_{(1^3)}}&=-\ket{T_{(1^3)}}\,,&\qquad
  R(\sigma_2)\ket B&=\tfrac12\ket B+\tfrac{\sqrt3}{2}\ket A\,,
\end{aligned}
\end{equation}
and the forward pass gives
\begin{equation}
  U_{3,\rm forward}\ket\psi=\ket2\ket\Phi\,,
\end{equation}
with
\begin{equation}
  \ket\Phi
  =\frac{1}{\sqrt6}\Bigl(\ket{T_{(3)},T_{(3)}}+\ket{T_{(1^3)},T_{(1^3)}}\Bigr)
  -\frac{1}{2\sqrt3}\bigl(\ket{A,A}+\ket{B,B}\bigr)
  +\frac12\bigl(\ket{B,A}-\ket{A,B}\bigr)\,.
  \label{eq:s3-Phi}
\end{equation}
This is $F_3\ket g$. In Eq.~\eqref{eq:qft}, the irreps $(3)$ and $(1^3)$
contribute $1/\sqrt6$ times $1$ and the sign of $g$, which is $+1$, and the
irrep $(2,1)$ contributes $1/\sqrt3$ times the entries of
\begin{equation}
  R_{(2,1)}(g)=R_{(2,1)}(\sigma_2)R_{(2,1)}(\sigma_1)
  =\begin{pmatrix}-\tfrac12\;&-\tfrac{\sqrt3}{2}\\[2pt]
  \tfrac{\sqrt3}{2}\;&-\tfrac12\end{pmatrix}
\end{equation}
in the basis $(A,B)$ of Eq.~\eqref{eq:s3blocks}. The tableaux are now
correct, and only the digit $\ket2$ remains.

\subsection{Level 3: mixing and amplification}

At $m=3$, Eq.~\eqref{eq:km} gives $k_3=1$ and $\theta_3=\pi/6$, so
$\sin\theta_3=1/2$ and Eq.~\eqref{eq:mix} reads
\begin{equation}
  \Mix^\dagger\ket0_T=\frac12\bigl(\ket0_T+\ket1_T+\ket2_T+\ket3_T\bigr)\,.
\end{equation}
On the two qubits of the digit register, $\Mix=H\otimes H$ has this action,
since $H\otimes H$ is its own inverse. With $\ket2=\ket{10}$,
\begin{equation}
  \ket u\equiv U_{3,\rm attempt}\ket\psi
  =\frac12\bigl(\ket0+\ket1-\ket2-\ket3\bigr)\ket\Phi
  =\frac12\ket v+\frac12\bigl(\ket1-\ket2-\ket3\bigr)\ket\Phi\,,
\end{equation}
where $\ket v=\ket0\ket\Phi$ is the target. The success amplitude is
$\sin\theta_3=1/2$, as in Eq.~\eqref{eq:forward}.

Since $\Pi_{\rm success}\ket u=\tfrac12\ket v$, Eq.~\eqref{eq:reverse} gives $\Pi_{\rm in}U_{3,\rm attempt}^\dagger\ket v=\tfrac12\ket\psi$.
We write
\begin{equation}
  U_{3,\rm attempt}^\dagger\ket v=\tfrac12\ket\psi+\ket x\,,
  \qquad \Pi_{\rm in}\ket x=0\,.
\end{equation}
One round of $W_3$ then acts as
\begin{align}
  (I-2\Pi_{\rm success})\ket u&=\ket u-\ket v\,,\\
  U_{3,\rm attempt}^\dagger\bigl(\ket u-\ket v\bigr)&=\tfrac12\ket\psi-\ket x\,,\\
  (I-2\Pi_{\rm in})\bigl(\tfrac12\ket\psi-\ket x\bigr)&=-\tfrac12\ket\psi-\ket x\,,\\
  -U_{3,\rm attempt}\bigl(-\tfrac12\ket\psi-\ket x\bigr)&=\tfrac12\ket u+\bigl(\ket v-\tfrac12\ket u\bigr)=\ket v\,,
\end{align}
where the last line uses $U_{3,\rm attempt}\ket x=\ket v-\tfrac12\ket u$.
Hence
\begin{equation}
  W_3\,U_{3,\rm attempt}\ket\psi=\ket0\otimes F_3\ket g\,,
\end{equation}
which is Eq.~\eqref{eq:exact-step} with $k_3=1$. In the plane of
Theorem~\ref{thm:exact-step}, the attempt starts at the angle
$\theta_3=\pi/6$, and one round rotates it by $2\theta_3$ to $\pi/2$. The
same computation erases the digit at level $2$, where also $k_2=1$ and
$\theta_2=\pi/6$. Level $3$ uses two applications of $U_{3,\rm attempt}$ and one of $U_{3,\rm attempt}^\dagger$.

\section{Resource Estimate}
\label{sec:resources}
\label{sec:encoding}

This appendix reports the quantities of Theorem~\ref{thm:rotation-count} for
one implementation of the circuit: $C_{\rm rot}$, $C_{\rm rest}$, and the
number of qubits. The implementation is written in Qualtran \cite{harrigan2024qualtran}, which
counts the gates and the qubits, and is available in the accompanying
repository~\cite{RajakumarRathoreZhou2026Code}. We describe it only as far as the numbers require, as we expect it to improve; the details
are in the repository. In particular, we expect $C_{\rm rot}$ and $C_{\rm rest}$ to improve, and there is scope for further efficiency in the the way the input and output is encoded.

We count logical qubits and \emph{Toffoli-class} gates (Toffoli gates,
temporary AND gates, and controlled swaps, each counted as one). Single-qubit
rotations by fixed angles are reported separately and not converted into $T$
gates. Clifford gates and depth are not counted. The target accuracy in
operator norm is $\epsilon$.

\paragraph{Implementation.} The scaling $\widetilde O(n^{5/2})$ holds with
the encoding and the circuits of BGO (Theorem~\ref{thm:rotation-count}); the
implementation differs from them in constant factors only. It stores each
entry of $P$ as its content, in $\lfloor\log_2n\rfloor+2$ qubits, each entry
of $Q$ as an index among the removable boxes of the shape at that point, in
at most $\lceil\frac12\log_22n\rceil$ qubits, and $\lambda$ as the contents
of its addable and removable boxes, in $O(\sqrt n\log n)$
qubits. The stored shape is not changed during a level. The angles of $\Grow$ are therefore computed once per level and reused in every attempt.
For the input reflection, it suffices to test that a flag is zero and the content register of entry $m$ is empty.
To verify Step~1 of Lemma~\ref{lem:two-actions}, suppose $\Grow$ added box $a$ and the inverse move leaves $m$ in a different removable box $a'$ of $\lambda+a$.
Then $a'$ was already removable in $\lambda$, so its content differs from every addable content of $\lambda$ and has zero amplitude on the empty register after $\Grow^\dagger$.
Thus only the branch with $a'=a$ can pass the test, in which case the saved copy clears and the rest of the proof applies unchanged.

A Young rotation is a rotation by the angle $2\arcsin(1/|\Delta|)$
(Section~\ref{sec:rotation-count}), where $\Delta$ is the difference of the
two stored contents, applied to the qubit that records their order. Since the
angle depends on the tableau, the implementation computes
$\arcsin(1/|\Delta|)$ into a register of $b$ bits, rotates the qubit by the
angle held in this register, and uncomputes the register.
A rotation by an angle held in a register costs one addition of $b$
bits~\cite{Gidney_2018}. The angle $\arcsin(1/|\Delta|)/2\pi$ is read from
a table of 16 constants for $|\Delta|<16$, and is otherwise computed from
$\lceil b/8\rceil$ terms of its series in $1/|\Delta|$ with integer divisions
by $|\Delta|$. It is computed once and uncomputed by measurement, so
$C_{\rm rot}\approx wb^2/8+4b+8w$ with $w=\lfloor\log_2n\rfloor+2$, within
$1\%$ of the entries of Table~\ref{tab:resources}. The number of bits is
$b=\frac52\log_2n+\log_2\frac1\epsilon+O(1)$, the smallest for which the
errors of all computed angles sum to at most $0.99\,\epsilon$ in
Theorem~\ref{thm:rotation-count}. The remaining $0.01\,\epsilon$ is left
for synthesizing the single-qubit rotations by fixed angles, which cannot be implemented exactly with a
discrete gate set. The repository reports their number and the precision
each requires;
with standard synthesis, their cost is negligible against the Toffoli-class count.

\begin{lemma}[Remaining operations]
\label{lem:rest}
In this implementation, the operations other than the Young rotations use
$C_{\rm rest}= O(n^2\poly\log (n/\epsilon))$ Toffoli-class gates and $\pi n^{3/2}+O(n)$
single-qubit rotations by fixed angles.
\end{lemma}

\begin{proof}
Apart from the Young rotations, one attempt at level $m$ applies $O(\sqrt m)$
rotations of $\Grow$, one for each addable box, using $O(b+\log n)$ gates each,
and $\Mix$ and the reflections use $O(\log m)$ gates. Level $m$ has
$2k_m+1=O(\sqrt m)$ attempts, which together cost $O(\sqrt m)\cdot O(\sqrt m\,(b+\log n))=O(m(b+\log n))$. The
computation of the angles of $\Grow$ and the update of the stored shape,
which are done once per level, also cost $\widetilde O(m)$. Summing over $m$
gives $\widetilde O(n^2)$. Each application of $\Mix$ uses three single-qubit rotations by fixed angles, and by
Eq.~\eqref{eq:query-count} there are
$\sum_{m=2}^n(2k_m+1)\le\sum_{m=2}^n(\frac\pi2\sqrt m+2)
=\frac\pi3n^{3/2}+O(n)$ of them, which gives $\pi n^{3/2}+O(n)$.
\end{proof}

Note, the above lemma accounts for essentially all the single-qubit rotations by fixed angles in the circuit:
the Young rotations and the rotations of $\Grow$ use angles held in
registers, which are applied by addition into that state.

\paragraph{Qubits.} The two tableaux use $\frac32\,n\log_2n+O(n)$ qubits. The
shape and the workspace add
$O\bigl(\sqrt n\,\log(n/\epsilon)\bigr)+\mathrm{poly}\log(n/\epsilon)$. Any
encoding of the output needs $\log_2(n!)=n\log_2n-O(n)$ qubits, so the count
is within a factor $3/2$ of optimal at leading order.

\begin{table}[h]
\centering
\begin{tabular}{rrrrrr}
\toprule
$n$ & $b$ & $N_{\rm rot}(n)$ & $C_{\rm rot}$ & Toffoli-class gates & qubits\\
\midrule
$10^2$ & $28$ & $6.64\times10^{4}$ & $9.66\times10^{2}$ & $1.20\times10^{8}$ & $2.32\times10^{4}$\\
$10^3$ & $37$ & $2.03\times10^{7}$ & $2.10\times10^{3}$ & $5.10\times10^{10}$ & $5.62\times10^{4}$\\
$10^4$ & $45$ & $6.33\times10^{9}$ & $4.11\times10^{3}$ & $2.73\times10^{13}$ & $3.04\times10^{5}$\\
$10^5$ & $53$ & $1.99\times10^{12}$ & $6.65\times10^{3}$ & $1.34\times10^{16}$ & $2.87\times10^{6}$\\
$10^6$ & $61$ & $6.29\times10^{14}$ & $1.01\times10^{4}$ & $6.37\times10^{18}$ & $3.25\times10^{7}$\\
\bottomrule
\end{tabular}
\caption{Resources reported by the repository at $\epsilon=10^{-3}$: the bits
$b$ of a rotation angle, the number $N_{\rm rot}(n)$ of Young rotations, the
Toffoli-class gates $C_{\rm rot}$ of one Young rotation, and the totals for
the whole transform.}
\label{tab:resources}
\end{table}

\paragraph{Results.} The Young
rotations account for more than $99\%$ of the Toffoli-class gates at $n=10^6$,
about $84\%$ at $n=10^3$, and $53\%$ at $n=10^2$, where the arithmetic that
computes the angles of $\Grow$ takes $45\%$. A cheaper way to apply the
Young rotations in $\Move$ therefore lowers the gate count directly
for large $n$, while for $n\leq 10^2$ the angles of $\Grow$ matter as much.
At
$n\geq10^4$, more than three quarters of the qubits store the two output tableaux, while at $n=10^3$ less than a third, and at $n=10^2$ less than $10\%$.  We expect these estimates to be loose, especially for small $n$,
where, for instance, tables of precomputed angles become feasible.

\end{appendices}

\bibliographystyle{unsrt}
\bibliography{refs.bib}

\end{document}